# Remote kilometer-scale filament-induced breakdown spectroscopy (FIBS)

Manh S. Le*[1], Patrick J. Skrodzki[1], Andrew DeRusha[1], Nicholas Sitaras[1], Adrian King[2], Jack Hitchens[2], Xianglei Mao[3], Jose Chirinos[3], Vassilia Zorba[3], Sivanandan Harilal[4], Maksim Y. Livshits*[1]

[1]Los Alamos National Laboratory
[2]AWE Nuclear Security Technologies
[3]Lawrence Berkeley National Laboratory
[4]Pacific Northwest National Laboratory

Laser-induced breakdown spectroscopy (LIBS) is a versatile tool for real-time elemental surface analysis even at a distance. Extending the range of this technique would dramatically expand the utility of LIBS especially as a fieldable capability. Here, we demonstrate, for the first time, remote FIBS on lead targets at a new record distance greater than 500 m on lead, brass and stainless steel targets over 200 m by leveraging nonlinear propagation of intense, ultrashort-pulsed lasers in air called filamentation. We also report filament-induced ablation of a zirconium target at a record distance of 900 m, indicating ranges up to a kilometer are within reach with current capabilities.

Laser-induced breakdown spectroscopy (LIBS) is a powerful technique for *in situ*, real-time elemental analysis of target surfaces including metals [1-2], glass [3], organics [4], minerals [4-6], etc. In brief, during LIBS, a laser pulse ablates a target surface and initiates breakdown of the ablated material forming a plasma, and the resultant plasma emission is collected and immediately measured to determine the elemental composition. This method requires no sample preparation nor information and only a line of sight to the target. The relative simplicity and ease-of-use of LIBS lends itself to numerous practical applications including waste management [3], space research [5-6], geological surveying [7], and nuclear nonproliferation [8]. However, laser ablation for LIBS necessitates relatively high laser intensities on the order of 1-10 $GW/cm^2$ for ionization, necessitating a strong focus and short duration.

To this end, nanosecond-pulsed laser systems [1-6] have typically been used for LIBS in the literature. Unfortunately, nanosecond laser systems operating within the linear optics regime require a very strong focus to achieve the requisite intensity for surface ablation, and this requirement scales poorly with distance. The laser focusing condition thus puts a constraint on the achievable range with such systems, which is typically 10-100 m [9] for standoff detection applications. Impractically large lenses or other focusing optics with ~meter-scale apertures become required to maintain a small focal spot size to distances exceeding ~100 m. However, such focusing limitations can be bypassed by using shorter femtosecond-pulsed lasers [8,10-13] exploiting a nonlinear optical phenomenon known as filamentation [14] in air. When a laser pulse above a critical power propagates in media, it induces an intensity-dependent change in the nonlinear part of the refractive index and self-focuses. As the laser self-focuses to a small and intense spot, ionization arrests self-focusing, and the resultant free electron density gradient induces defocusing. In turn, this plasma defocusing reduces ionization and restarts self-focusing processes in a cyclical pattern. As such, propagation in this dynamic equilibrium of nonlinear self-focusing, ionization-induced defocusing, and linear diffraction is known as filamentation, and the resultant self-focused beamlets are known as filament cores. The filament cores are sustained from losses due to ionization, diffraction, etc., by a copropagating reservoir of light from the weaker periphery of the filamenting beam via spatiotemporal optical vortices that result from the phase-shear boundary between the intense core and the weak reservoir [15]. Filamentation enables high-intensity spots on the order of $10^{13}$ W/cm$^2$ to be practically delivered and maintained to at least the kilometer scale [16]. Increasing the range of LIBS to greater distances would greatly expand the utility of this technique for all the applications listed above. Increased sensing distance is crucial in the field for applications where targets to be analyzed are otherwise inaccessible due to geography or other hazards including (chemical [17], explosive [18-19], or radiological hazards [8]).

By switching to femtosecond pulses and taking advantage of filamentation, other groups can attain remote LIBS—or filament-induced breakdown spectroscopy (FIBS) measurements at 90 [11] and 180 m [12]. Since these results, femtosecond laser systems have achieved substantial improvements in power, reliability, and quality. In this work, we build a long-distance LIBS capability at an outdoor kilometer long range with spatiotemporal control of filament parameters to achieve distance-dependent intensity targeting. We measure filament burn patterns along the kilometer range and observe filament propagation and ablation of metal targets, for the first time, to 900 m. Finally, we demonstrate, for the first time, collection of FIBS spectra and detection of a lead target out to 510 meters, showing the resilience of this technique outside of the laboratory and opening the door to kilometer lengths for field use.

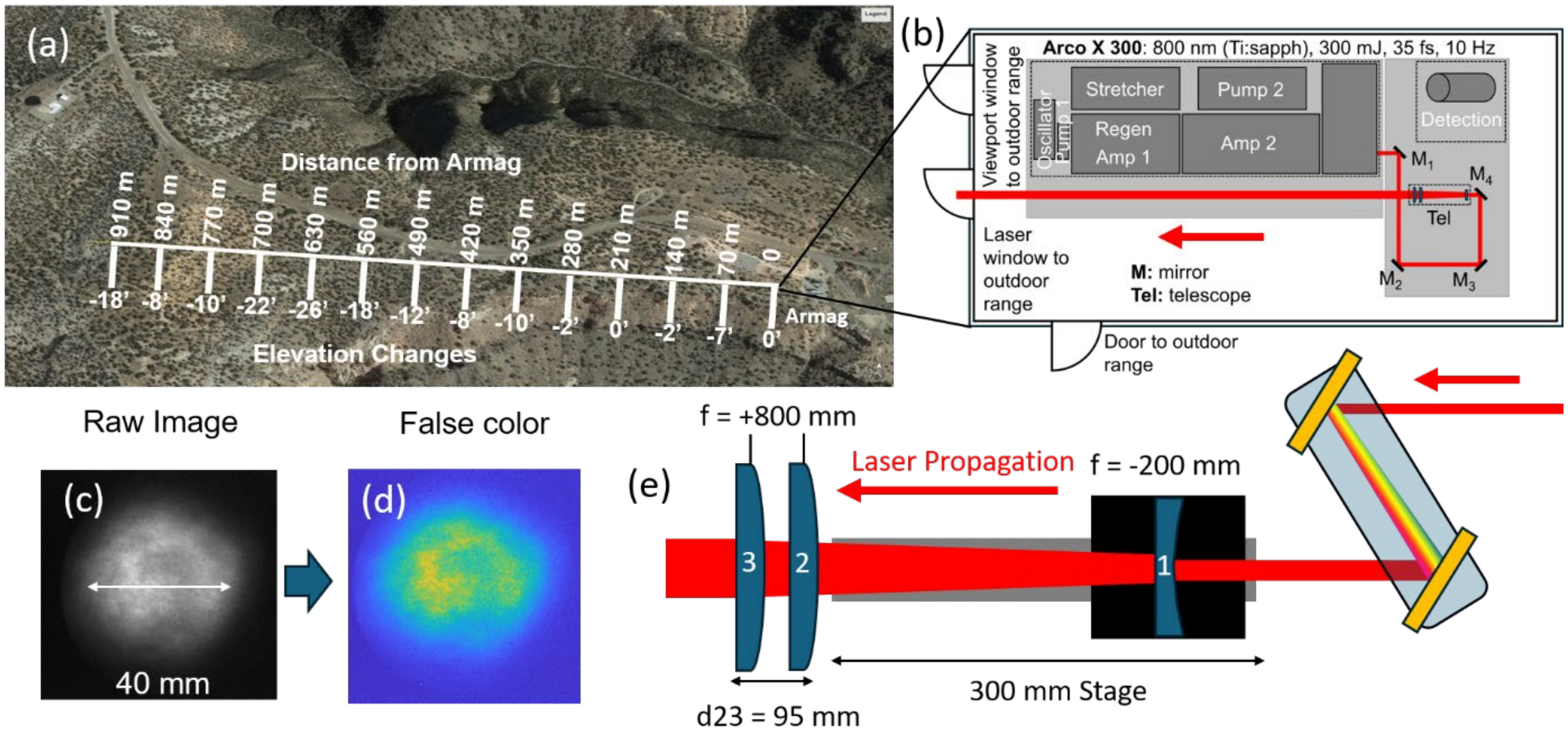

Figure 1: Depicted here is the overall experimental design and set-up for remote laser-induced breakdown spectroscopy. Fig. 1(a) This satellite view of the field site shows the nearly kilometer long testing range in which these experiments were performed. The *Armag* which houses the laser system and diagnostics is seen in the far right of the frame. Fig. 1(b) zooms in on the *Armag* to show the internal layout of the laser source, optics, and collection system. Figs. 1(c) and 1(d) show the beam profile from the Arco at the *Armag*. Fig. 1(e) illustrates the compressor and 3-lens (labeled 1-3) adjustable launching telescope used for spatiotemporal control of the laser and consequently the laser filaments.

In order to perform these long-distance FIBS experiments, a 10-TW class Arco laser system and a long-distance collection telescope are installed inside an *Armag* container unit with access to a kilometer-scale outdoor testing range. Figure 1(a) gives an overview of the testing range. The *Armag* which houses the laser and collection systems is located in the right of the image and is small with respect to the site. The range extends to the left from the *Armag*, providing a straight, clear, ~kilometer long, beam path with no obstructions; though, there are substantial elevation changes/terrain along the range marked in the satellite image. Figure 1(b) zooms in on the *Armag* and illustrates the basic layout of the laser and collection systems inside. The system is a commercial Ti:sapphire *Arco* system (*Amplitude*), which emits a 300-mJ, 35-fs laser pulse at a 10-Hz repetition rate. Internal compressor gratings enable temporal control of the pulse, allowing fine control over initiation of filamentation. From the *Arco*, the laser pulse is launched into an adjustable three-lens telescope as shown in Fig. 1(e). A stage varies the distance between the three lenses and enables tunable spatial focusing, providing additional intensity control. The three-lens system was chosen to better correct for aberrations. Once optimized, the laser pulse is directed outside and propagates as a filament down the testing range where there are two irises for alignment and space for targets before terminating at a backstop at 1 km. Figures 1(c) and 1(d) are CCD images that display the beam profile of the filamenting laser pulse collected at the *Armag*. After the pulse ablates the target, the broadband plasma emission is collected using a 12-in. single lens telescope (Orion Optics CT12 with a UV-enhanced primary mirror). A fixed beamsplitter is placed at the output of the telescope to transmit 70% of the light into a lens coupled fiber bundle and 30% of the light into a CCD. A manual stage is used to adjust the image plane into the CCD to assist in telescope positioning. The fiber bundle couples the light into a Princeton instruments i2150 spectra graph with 300 nm blazed 600 lines/mm dispersion grating. An Andor iStar gated sCMOS 18U63 detector is used for all LIBS experiments.

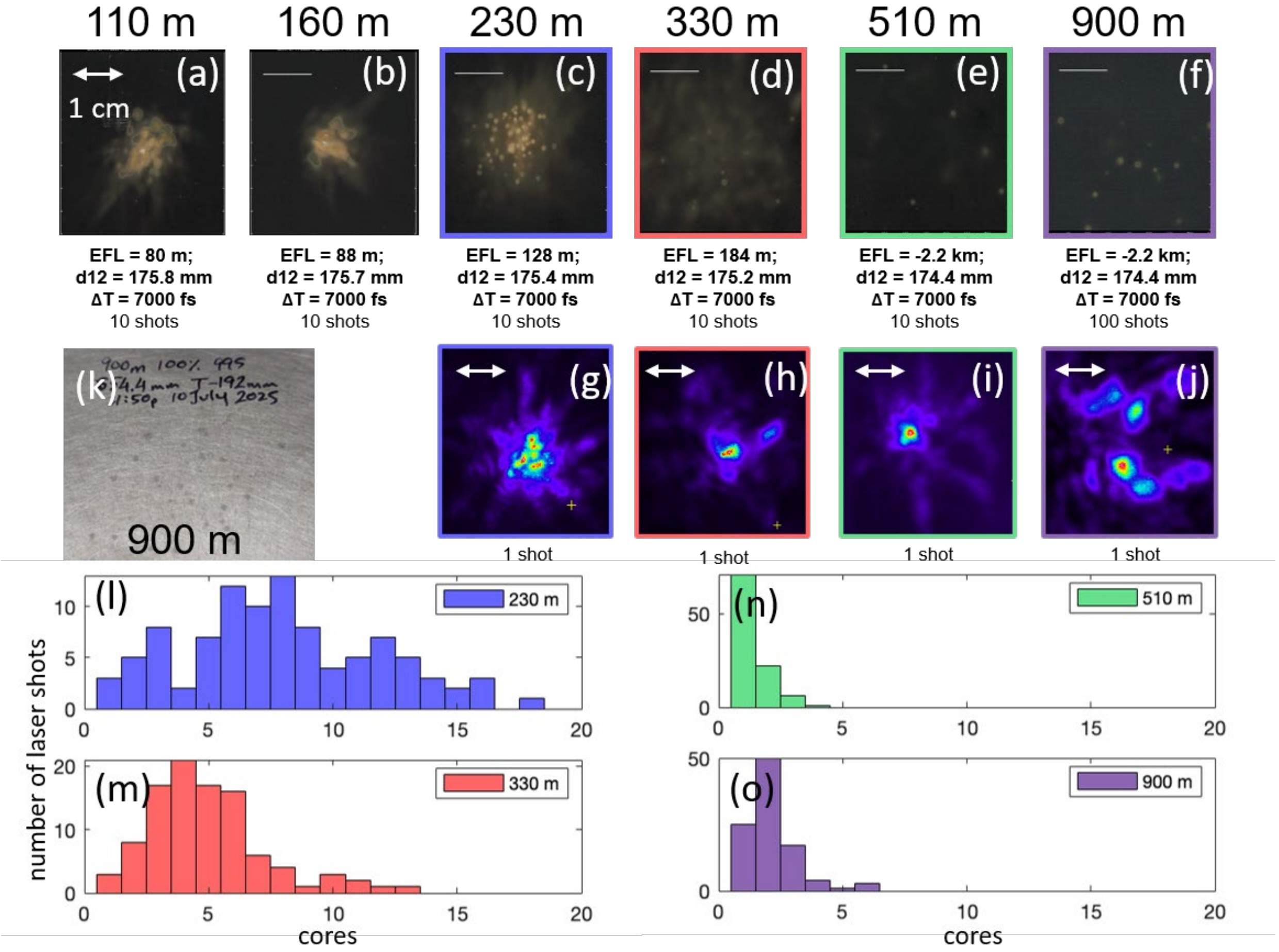

Figure 2: Long-distance filamentation measurements. Figures 2(a-f) are burn patterns from multi-filamentation of a 2500 fs laser pulse at various distances from 110 to 900 m. The choice of distances is constrained by terrain and elevation changes shown in Fig. 1(a). Each burn indicates a filament core, and d12 is the spacing between lens 1 and lens 2 of the launching telescope in Fig 1(e). For comparison, figures 2(g-j) are CCD single-shot images of the beam profile at each distance. As with the Figs. 2(a-f), the filaments are tightly grouped at the start and become fewer and sparser with distance. Figure 2(k) shows ablation patterns on a Zr target at 900 m. Figures 2(l-o) are histograms indicating the number of cores observed at each distance based on burn patterns.

To perform long range FIBS, there are two major considerations, the needs to: (1) deliver a high-intensity filament to ablate the target at a given distance, and (2) collect the resultant breakdown emission spectrum. To understand how the filamentation properties, including the number and spread of filaments, change with varying spatiotemporal focusing conditions, the spatial focusing conditions are adjusted by changing the telescope optics, while the temporal focusing conditions are changed by moving the compressor grating. Real-time measurements of atmospheric properties, such as turbulence, pressure, temperature, and relative humidity, are also made and correlated with the filamentation properties. We first optimize the laser beam for filamentation and demonstrate the delivery of sufficient intensities for target ablation out to 900 m. The results are shown in Figure 2. Figs. 2(a-f) are burn patterns collected at distances of 110, 160, 230, 330, 510, and 900 m from the start of the testing range using burn cards (*Kentek ZAP-IT®*). Filament parameters are optimized for each distance, such that the filament can ablate a metal target at each distance. We note that we are limited in which distances we can collect measurements by the terrain, which varies in elevation by as much as 25 meters over the length of the beam path. Looking back at Fig. 1(a), these distances are chosen for minimal elevation change from the *Armag*. In Fig. 1(a) at 110 meters, many filament cores are observed such that they appear overlapped. As the distance increases, the number of surviving filament cores begins to decrease, and they change from tightly grouped to sparse. By 230 m, there are still many filaments though fewer and they are spread out. However, we demonstrate, in Figs. 2(e) and 2(f), few filament cores survive out to as far as 900 m with a handful of cores visible in the burn patterns. The CCD images of the beam profile from scatter off a target or screen in Figs. 2(g-j) are consistent with the burn card measurements with many tightly grouped filament cores at 230 m and only a handful at 330 m and beyond. Fig. 2(k) shows ablation craters on a Zr target demonstrating laser ablation for FIBS as far as 900 m away. Figs. 2(l-o) display the statistics for the number of surviving filaments at 230, 330, 510, and 900 m, respectively, which further support this. Notably, in Figs. 2(g-h), while the number of filaments per burn card averages of 8.25 ± 4.35 and 4.95 ± 2.37, respectively, with some showing as many as 10 or 15 filament cores, there is a large spread due to the less controllable outdoor environment whereas in Figs. 2(m) and 2(n), the number of filaments after optimization is, on average, 1.4 ± 0.6 at 510 m and 2.2 ± 1.1 at 900 m, respectively, with a similar standard deviation as a proportion of the mean. Thus, we have successfully demonstrated the ability to consistently filament and ablate metal targets nearly a kilometer away with this system.

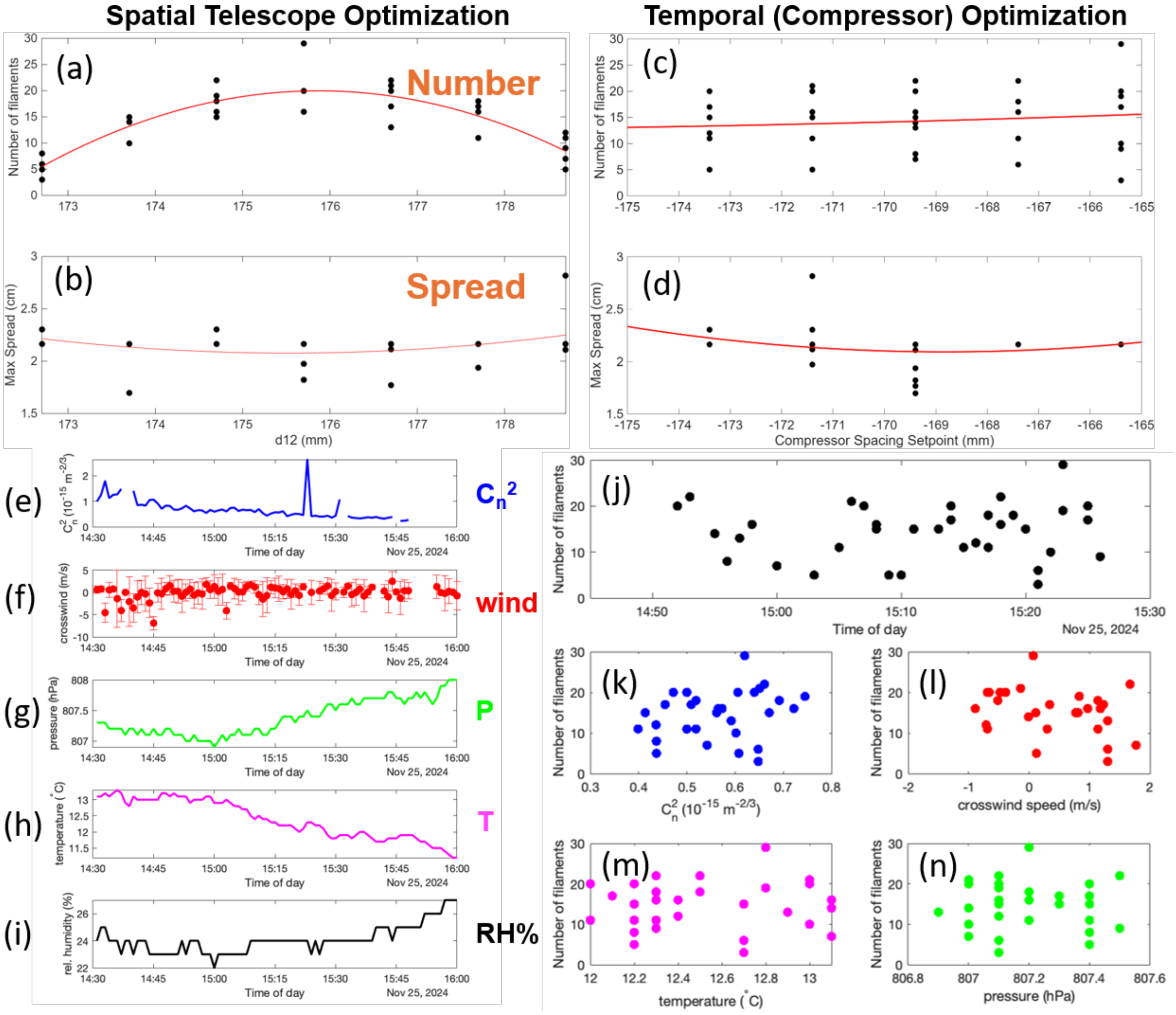

Figure 3: These plots show the spatiotemporal optimization using the telescope (spatial) and the compressor (temporal) to optimize the number and variability of the filaments as well as the effect of outdoor atmospheric conditions on filamentation. Figs. 3(a-b) show (a) the number of filaments and (b) the spread in number of filaments with respect to telescope spacing d12 between lens 1 and 2 in Fig. 1(e). Figs. 3(c-d) then illustrate the same but for the compressor spacing. Figs. 3(e-i) show relevant atmospheric conditions during the experiment: (e) turbulence, (f) wind, (g) pressure, (h) temperature, and (i) humidity. Figs. 3(j) then plot the number of filaments recorded for the time of day and Figs. 3(k-n) then plots those points against the (k) turbulence, (l) wind speed, (m) temperature, and (n) pressure at the times recorded.

From here, we work to optimize the filamentation from our laser system. To understand how the filamentation properties, including the number and spread of filaments, change with varying spatiotemporal focusing conditions, the spatial focusing conditions are adjusted by changing the telescope optics, while the temporal focusing conditions are changed by moving the compressor grating. Real-time measurements of atmospheric properties, such as turbulence, pressure, temperature, and relative humidity, are also made and correlated with the filamentation properties. Figure 3(a-d) shows the results of this spatiotemporal optimization. Fig. 3(a) and Fig. 3(b) show the effect of the telescope spacing on the number and spread in number of filaments, respectively while Figs. 3(c) and 3(d) show the effect of the compressor spacing. Comparing Figs. 3(a) and 3(c), it is clear that spatial optimization is more impactful and sensitive than temporal optimization in influencing the number of filaments generated. The same story emerges with Figs. 3(b) and 3(d) where the telescope is again more influential in changing the spread in the number of filaments. This offers a coarse adjustment with the telescope and a fine adjustment with the compressor. The optimal settings for both number and spread of filaments based on this scan are found to be 175.7 mm for the telescope spacing and compressor setpoint of -169.4 mm corresponding to a pulse duration of 1800 fs, negatively chirped. As part of the optimization, we also examine the effect of outdoor atmospheric conditions shown in Figs. 3(e-i) on filamentation. Figs. 3(j-n) show little to no correlation with varying atmospheric conditions, indicating that filamentation itself is not significantly adversely affected for this range of conditions. While the range of conditions observed over this period were too narrow to fully characterize their effect, it demonstrates that filamentation can stand up to realistic field conditions over km-scale distances.

After demonstrating filamentation out to 900 m, next we collected the emission off a target and measure the emission spectrum from these distances. Single-shot FIBS measurements of ablation on different metal targets are taken at 230 m and are plotted here in Fig. 4 for (a) lead, (b) stainless steel, and (c) brass along with the spectral lines for the prominent peaks for the composite elements from the NIST database [20]. In Fig. 4(a), for lead, we observe multiple strong peaks in the emission spectrum, and these peaks line up with the known spectral lines for lead. The 406 nm line is especially prominent, which matches the NIST data. Lastly, Figure 4(b) shows the emission spectrum for the brass target and the expected spectral lines for both copper and zinc aggregated together. Especially prominent are peaks at 406, 481, 515, and 521 nm corresponding to Cu lines and a peak at 472 nm corresponding to a Zn I line, indicating detection of both the copper and zinc in the brass at 230 meters in a single shot. For stainless steel in Fig. 4(c), the picture is less clear as there are many peaks both in the emission spectrum and many expected lines for iron from the NIST data. However, unlike the brass target spectra, only Fe lines correspond to the visible peaks

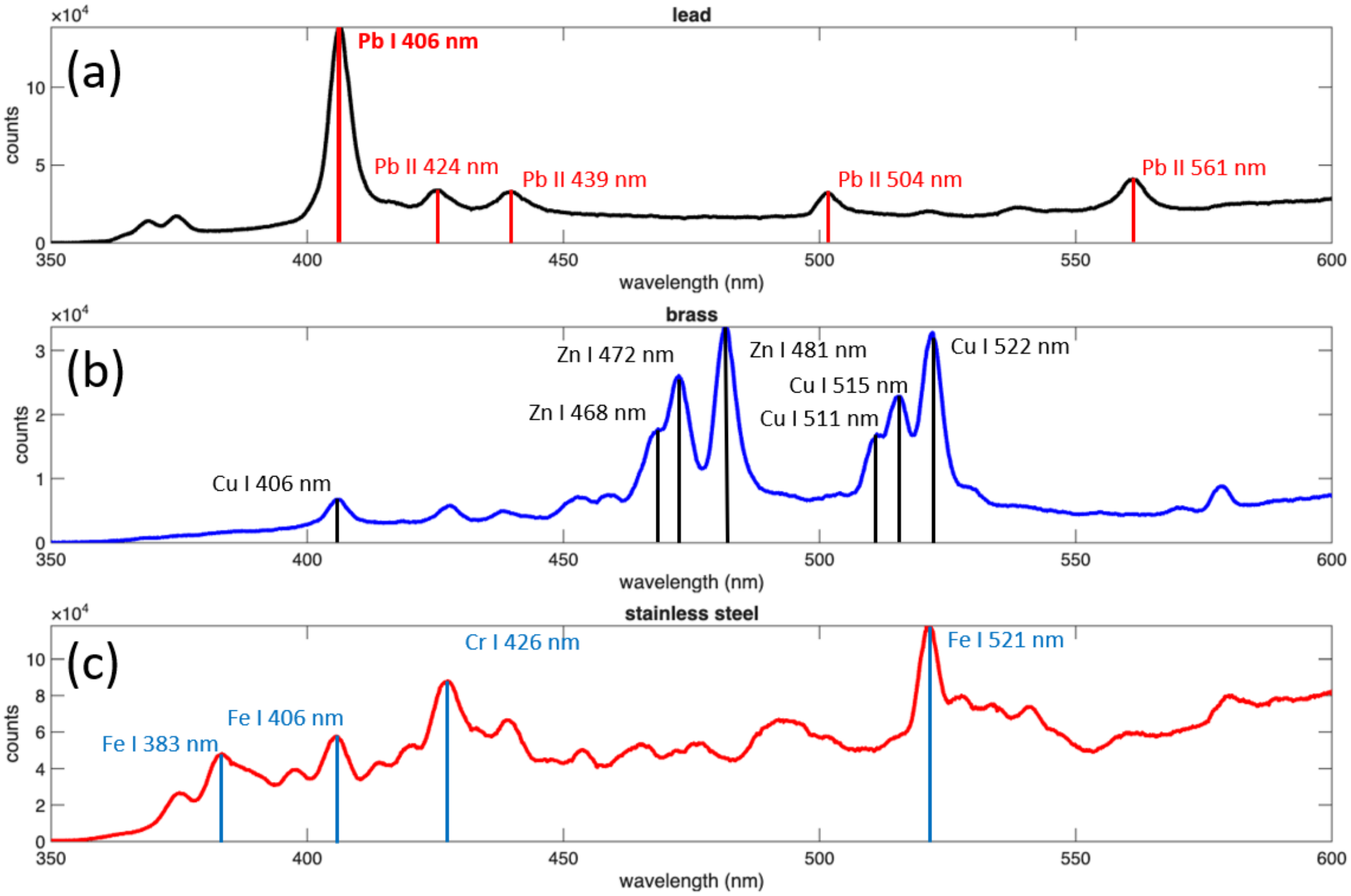

Figure 4: Single-shot FIBS spectra for (a) lead, (b) brass, (c) stainless steel targets ablated and measured at a distance of 230 m are plotted. The 406 nm line for Pb, in particular, has been bolded as the primary line used for analysis later. For each target, the known spectral lines from the NIST database [20] corresponding to the most prominent peaks in the emission spectrum are labeled.4

in these measurements rather than Cr or Ni, which also make up stainless steel in lower percentages than Cu and Zn in brass.

As distance increases, however, signal-to-noise decreases, and single-shot FIBS measurements are no longer feasible with the capabilities of our current collection apparatus. Instead, we aggregate emission spectra collected over many laser shots. Figure 5 shows the result of these many-shot measurements and the corresponding statistics. At 230 meters, there is significant variability in the spectral measurements: In Figs. 5(a-b), we specifically look at the 406 nm Pb line and plot the 100 highest-signal spectrograms measured at 510 m, the 100 lowest-signal spectrograms, and their means. In Fig. 5(a), there is a clear peak in the 406 nm spec tral region in each spectrogram while in Fig. 5(b), there is effectively no signal captured. This indicates that there is sufficient signal even for single-shot measurements at this distance, but other factors such as motion of the telescope, turbulence/scintillation, etc., may prevent this signal from being captured consistently by the optical setup used herein. However, averaging over many shots reveals a clear statistical difference that shows positive detection of the Pb line signature. Figures 5(c) and 5(d) plot histograms of the counts in the spectral region around 406 nm for distances of (c) 330 m and (d) 510 m. A significant shift in the distribution of counts emerges when the laser is on target compared to background thus showing detection of Pb’s 406 nm line even at distances greater than 500 m with many shots. Lastly, Fig. 5(e) displays the single-shot receiver operating characteristic (ROC) curve that is typical for weak-signal detection in the field, illustrating the probability of a true positive versus that of a false positive for a given single shot. At 230 m, single-shot detection is guaranteed, while the probability of true detection decreases as distance increases.

Detection of the 406 nm Pb line as far as 510 m indicates that the filament cores reaching the target are sufficient to ablate the target and generate emission for FIBS. The primary constraint on this technique remains the collection optics. Given that filament cores are observed surviving to 900 m as shown in Fig. 2, this suggests that with improvements to the collection telescope, FIBS can be performed as far as 900 m with current laser capabilities. At the same time, the speed and signal-to-noise of FIBS measurements for distances in between would be enhanced further.

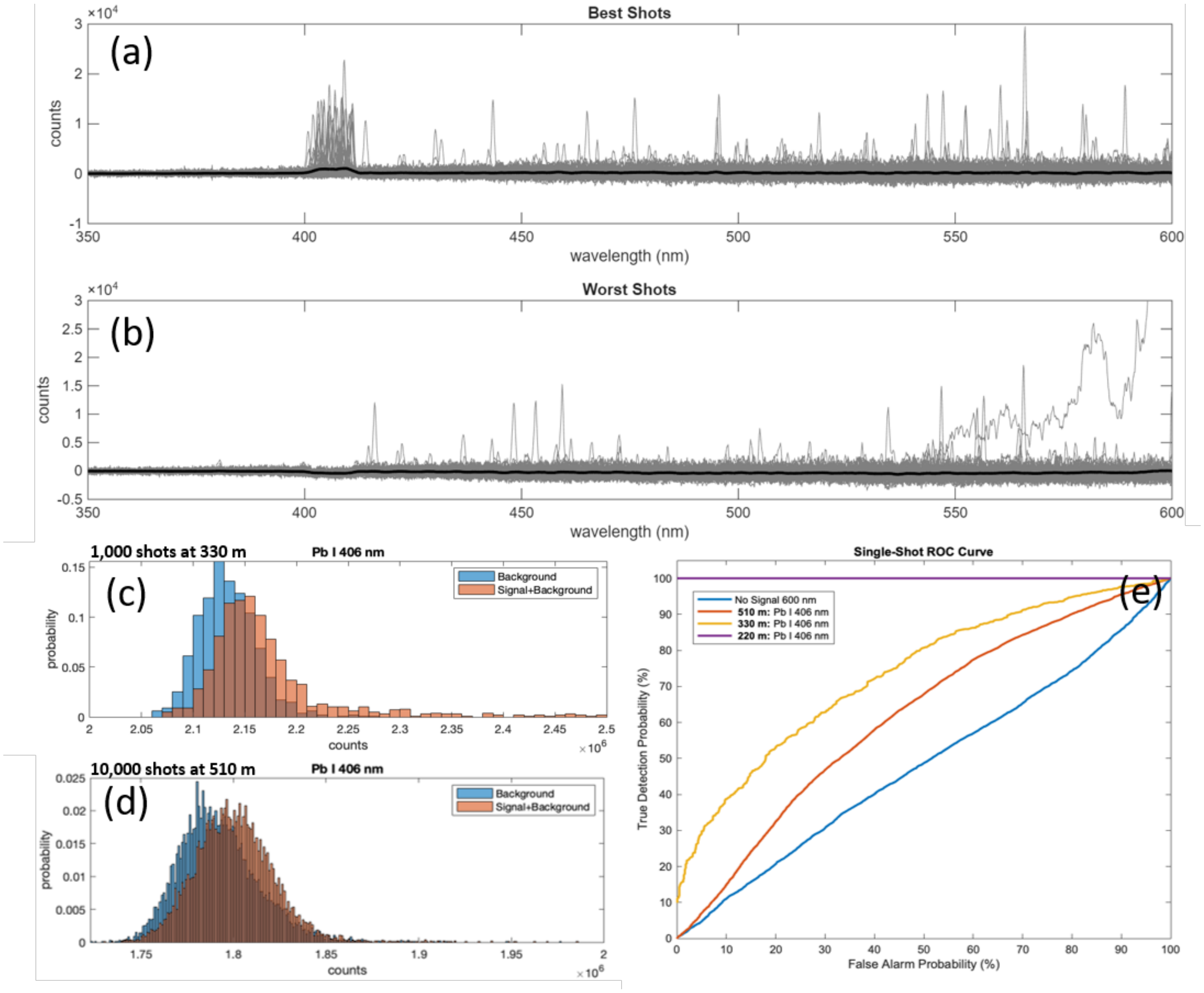

Figure 5: FIBS measurements performed at 330 m and 510 m requiring multiple shots. Figure 5(a) plots the 100 highest-signal spectrograms for the 406 nm Pb line with background subtracted and their mean from the many-shot spectral measurement at 510 m and Figure 5(b) plots the 100 lowest-signal spectrograms for the same line and their mean. Figs. 5 (c-d) plot statistical data from 1,000-shot and 10,000-shot spectral measurements performed at (c) 330 m and (d) 510 m as histograms, showing signal increase specifically in the range of lead’s 406 nm line compared to background. This difference is only consistently perceived over many shots. Fig. 5(e) compares the single-shot ROC curves for each distance versus background with detection being certain at 220 m and less effective with increasing distance.

In summary, we designed and implemented a long-distance, tunable LIBS system with spatio-temporal control over filamentation parameters on a kilometer long outdoor testing range, and with optimization, we demonstrated laser ablation as far as 900 m from the start of the range. To our knowledge, we have performed the farthest published FIBS measurements of a lead target more than 500 meters away and single-shot FIBS measurements of lead, stainless steel, and brass targets more than 200 meters away, demonstrating FIBS on alloyed targets in addition to single element targets at distance. These new capabilities expand the utility of FIBS as a tool for truly remote sensing in the field, enabling material analysis of otherwise inaccessible samples. Our results here place kilometer-length FIBS well within reach.

This work was supported by the DOE/NNSA Office of Defense Nuclear Nonproliferation Research and Development (DNN R&D).